\documentclass[aps,floatfix,twocolumn,nofootinbib,superscriptaddress,preprintnumbers]{revtex4-2} 

\usepackage{graphicx}
\usepackage{comment}
\usepackage{dcolumn}
\usepackage{bm}
\usepackage{physics}
\usepackage{amsmath,amssymb,color,float,mathrsfs} 
\usepackage{xparse,etoolbox}
\usepackage{etaremune}
\usepackage[capitalize]{cleveref}

\begin{document}

\preprint{TU-1337}
\preprint{RESCEU-40/26}

\title{Cosmic birefringence tomography with radio galaxies II:\\
Constraints on dark energy induced birefringence and its frequency independence}

\author{Fumihiro Naokawa}
\affiliation{Department of Physics, Tohoku University, Sendai, Miyagi 980-8578, Japan}
\affiliation{Departamento de F\'isica de la Tierra y Astrof\'isica, Universidad Complutense de Madrid, 28040 Madrid, Spain}
\affiliation{Research Center for the Early Universe, The University of Tokyo, Bunkyo-ku, Tokyo 113-0033, Japan}
\author{Toshiya Namikawa}
\affiliation{Center for Data-Driven Discovery, Kavli IPMU (WPI), UTIAS, The University of Tokyo, Kashiwa, 277-8583, Japan}%


\begin{abstract}
We constrain the redshift evolution of cosmic birefringence induced by dark energy using the standard cross samples obtained by Battye, Jackson \& Browne (2026). We conclude that dark-energy-induced birefringence for nonzero integer values of $n$ associated with the $n\pi$ phase ambiguity are rejected. If $n=0$, we obtain $\beta_{\mathrm{CMB}} = -0.3 \pm 1.3~\mathrm{deg}$ that could still include systematics from miscalibration angle. This result is consistent with zero but also includes the values of $\beta_{\mathrm{CMB}}$ reported from CMB observations within $1\sigma$. We further investigate the frequency dependence of the reported cosmic birefringence signal using our dataset, and obtain the most stringent constraint on the spectral index for the late time cosmic birefringence, $d = -0.11^{+0.39}_{-0.33}$, excluding Faraday rotation ($d=-2$) at more than $5\sigma$.
\end{abstract}

\maketitle


\section{\label{sec:Intro}Introduction}
Recently, multiple observations of the CMB have reported potential signals of 
global parity violation of the universe, called cosmic birefringence, which 
refers to a rotation of the polarization plane of photons during their 
propagation through the universe~\cite{Komatsu:2022nvu}. The observable is 
the net rotation angle accumulated over cosmic history, hereby denoted by 
$\beta_{\mathrm{CMB}}$, and has been reported as $\beta_{\mathrm{CMB}} = 
+0.34\pm0.09~$deg from Planck \& WMAP~\cite{Eskilt:2022cff}. 
The Atacama Cosmology Telescope (ACT) reported a nonzero birefringence angle of $+0.20\pm0.08~$deg. The joint analysis of these two independent observations with the ACT optics model prior
yields $\beta_{\mathrm{CMB}} = +0.277\pm0.057~$deg, excluding zero at 
$4.8\sigma$~\cite{Eskilt:2026imm}. Such an isotropic and frequency independent~\cite{Eskilt:2022wav} rotation is difficult to explain within the standard models of cosmology or particle physics, as it 
violates parity symmetry~\cite{Nakai:2023zdr}. Therefore, the cosmic 
birefringence signal has been attracting attention as a hint of new physics beyond the standard model, with ultra-light axion-like particles (ALPs) being one of the leading candidates~\cite{Carroll:1989vb, Carroll:1998zi,Fujita:2020ecn,Takahashi:2020tqv,Fung:2021wbz,Nakagawa:2021nme,Jain:2021shf,Choi:2021aze,Obata:2021nql,Nakatsuka:2022epj,Lin:2022niw,Gasparotto:2022uqo,Lee:2022udm,Jain:2022jrp,Murai:2022zur,Gonzalez:2022mcx,Qiu:2023los,Eskilt:2023nxm,Namikawa:2023zux,Gasparotto:2023psh, Ferreira:2023jbu, Yin:2024hba, Tada2024, Lee:2025yvn, Nakagawa:2025ejs, Kamada:2026vbw, Minotti:2026bkc, Minotti:2026ivu, Namikawa:2025doa, Yin:2026qlh, Kasai:2026qty}.

The origins of ALP-induced cosmic birefringence can be broadly classified into following categories~\cite{Minami:2020odp, Fujita:2020ecn}. The first is the case where the rotation occurred in the early 
universe before reionization. This corresponds to relatively massive ALPs ($m_\phi\gtrsim10^{-31}~$eV), which behave as dark matter. The second is the case where the rotation occurs in the late universe after reionization. This corresponds to ALPs with masses below $\sim 10^{-33}~\mathrm{eV}$, which are still slow-rolling today and behave as dark energy. 

There are still concerns on potential systematics in the reported cosmic birefringence measurements, such as miscalibration of the detector angle. 
The recent measurements reporting signals using Planck \& WMAP data estimated the miscalibration angle of the detectors, the major systematic error in the observation of cosmic birefringence, through its impact on the Galactic foreground emissions~\cite{Minami:2019ruj, Minami:2020xfg}, while the ACT analysis relied on dedicated optical simulations for the same purpose~\cite{ACT:2025fju}. 
However, concerns remain, including intrinsic foreground $EB$ correlations and the 
incompleteness of optical simulations~\cite{Lonappan:2026lof}. The Simons Observatory and BICEP/Keck Array 
are currently pursuing absolute polarization angle calibration to better 
than $0.1~\mathrm{deg}$ to confirm the 
signal~\cite{Murata2023, Polish2026}.

An alternative way to improving the angle calibration is to use the shape of the CMB polarization power spectra. For example, a future precise measurement of large-scale CMB polarization by LiteBIRD will provide conclusive evidence of cosmic birefringence if the rotation occurred before reionization, since such a signal cannot be mimicked by miscalibration systematics~\cite{Sherwin2023}. Nevertheless, it remains extremely difficult to obtain such conclusive evidence when the signal originates from the late universe, as it is hard to disentangle from instrumental systematics~\cite{Nakatsuka:2022epj, Carralot:2026kps}. Therefore, complementary and independent probes of cosmic birefringence beyond CMB observations are highly valuable.

In this context, independent tests using polarized astrophysical sources 
have been attracting attention~\cite{Naokawa:2025shr, Yin:2024fez}. When 
using polarized sources for measuring cosmic birefringence, the key challenge is determining 
the intrinsic polarization position angle, which is generally not 
measurable for individual objects. However, certain classes of objects, 
such as radio galaxies~\cite{Gardner_1963, Gardner_1966} and spiral galaxies~\cite{Stil:2008ew,Yin:2024hba}, are known to exhibit 
correlations between their polarization position angles and morphological 
position angles, which can be exploited as a statistical estimator of the 
intrinsic polarization angle . Such objects are referred to as ``standard 
crosses''~\cite{Naokawa:2025shr}. With a sufficiently large sample, we can reduce the uncertainty of the intrinsic rotation angle and measure cosmic birefringence.

The standard cross was first employed in pioneering tests of cosmic birefringence 
in the 1990s~\cite{Carroll:1989vb, Carroll:1997tc, Nodland:1997cc}, but 
had seen no major updates in the context of cosmology for decades. 
Battye et al. (2026)~\cite{Battye:2026apl}, 
hereafter referred to as BJB26, recently reported new results using 
approximately 7,000 sources, providing the first updated constraints since 
the CMB signal was reported. They reported $\beta = +0.2 \pm 1.0~$deg, which 
is not yet sufficient to confirm the signal but demonstrates the potential 
of this approach. Brügen et al. (2026)~\cite{Bruggen:2026uiv} increased the sample size to $\sim$30,000 with the Polarisation Sky Survey of the Universe's Magnetism (POSSUM) conducted by the Australian SKA Pathfinder (ASKAP)~\cite{Anderson2021} and reported $\beta=+0.48\pm0.35~$deg. Jackson et al. (2026)~\cite{Jackson:2026evt} used $\sim$250,000 sources from another survey (SPICE-RACS) of ASKAP~\cite{thomson2026rapidaskapcontinuumsurvey} reported $\beta=+0.09\pm0.16~$deg with an optimal weighting.

Using the subset of these samples with redshift information, one can perform a tomographic test of cosmic birefringence in the late universe. Although the current dataset does not yet have the sensitivity to test the simplest scenario explaining the CMB hint, several models remain testable with existing data. Ref.~\cite{Namikawa:2026ext} tested large-angle models proposed in Refs.~\cite{Naokawa:2024xhn, Namikawa:2025doa,Graham:2025dqn,Sirletti:2026pgv} as a further analysis of the BJB26 dataset. Ref.~\cite{Jackson:2026evt} also conducted several tomographic tests with their data.

This paper constrains dark-energy-induced cosmic birefringence using the BJB26 data. This paper is the second in a series of further analyses of the BJB26 dataset and is organized as follows. In this work, we investigate a tomographic test of cosmic birefringence induced in the late universe, based on a universal redshift profile called the ``dark energy profile'' predicted in Ref.~\cite{Naokawa:2025shr}. First, we test the $n\pi$ phase ambiguity cases using the dark energy profile. Second, we test and constrain the CMB birefringence angle. Finally, we constrain the frequency dependence of the reported rotation, assuming the rotation originates in the late universe.

\section{Cosmic birefringence} \label{Sec:biref}
In this section, we briefly review the time evolution of cosmic 
birefringence angle and how we can measure it with the CMB and late universe observations. Specifically, for low-redshift astrophysical observations,
we introduce the universal redshift profile predicted in Ref.~\cite{Naokawa:2025shr}, which is the main subject of the tests presented in this paper.

\subsection{Birefringence from the CMB}
Cosmic birefringence is produced by the interaction between ALPs and 
photons via the Chern-Simons term, $\mathcal{L}\supset-g\phi F_{\mu\nu}\tilde{F}^{\mu\nu}/4$, where $g$ is a coupling constant, $F$ is the electromagnetic tensor and $\tilde{F}$ is its dual. The total rotation angle depends only on the total excursion of the ALP field during propagation. Ignoring spatial fluctuations of the field, the rotation angle of photons emitted at redshift $z$ is expressed as~\cite{Fujita:2020ecn}
\begin{equation}
    \label{25092403}
    \beta(z) 
    =\frac{1}{2}g\int^{\phi(0)}_{\phi(z)}d\phi 
    =\frac{1}{2}g\left[\phi(0)-\phi(z)\right]
    \,,
\end{equation}
where $\phi(z)$ is the ALP field value at redshift $z$. 
Hereafter, we refer to $\beta(z)$ as the birefringence angle. Measuring this angle requires knowledge of the intrinsic polarization angle of the source, which is generally not available.

For the CMB, this parity-violating rotation generates a nonzero 
cross-correlation between the $E$-mode and $B$-mode polarization, which 
is absent in the $\Lambda$CDM model. The $EB$ power spectrum induced by 
cosmic birefringence is given by~\cite{Zhao:2015mqa}
\begin{equation}
    \label{23041102}
    C_l^{EB}=\frac{1}{2}(C_l^{EE}-C_l^{BB})\tan(4\beta_{\mathrm{CMB}})
    \,,
\end{equation}
where $C_l^{EE}$ is the $E$-mode power spectrum, $C_l^{BB}$ is the $B$-mode power spectrum, and $\beta_{\mathrm{CMB}}$ denotes the birefringence angle of CMB photons released at the last scattering surface at $z\sim10^3$. 
In the absence of a primordial $C_l^{EB}$, the birefringence angle can be measured as~\cite{Zhao:2015mqa, Naokawa:2024xhn}
\begin{equation}
    \label{24011910}
    \beta_{\mathrm{CMB}} = \frac{1}{4}\arctan
    \left(
    \frac{2C_l^{EB}}{C_l^{EE}-C_l^{BB}}
    \right)
    +n\pi~~~(n\in\mathbb{Z}).
\end{equation}

Multiple analyses of CMB polarization data, including Planck, WMAP, and ACT, have reported a nonzero $C_l^{EB}$ amplitude, with the first term of Eq.~\eqref{24011910} measured to be in the range $0.2$--$0.3~\mathrm{deg}$. The integer $n$ is in general degenerate and cannot be determined from CMB observations alone. It has been shown that the CMB can partially break this degeneracy when the rotation occurs in the early universe~\cite{Naokawa:2024xhn}. However, this becomes extremely difficult when the rotation is dominated by contributions from the late universe. In contrast, standard crosses in the local universe are expected to break this degeneracy more easily.

After testing the nonzero $n$ cases, the $n=0$ case remains the 
ultimate and most challenging target. In this case, the total rotation angle throughout cosmic history is of order $0.1~\mathrm{deg}$ or less, making its detection extremely difficult. 
In particular, when the rotation is predominantly sourced by the late universe, the birefringence signal estimated from CMB data is almost completely degenerate with potential systematics from absolute miscalibration angle. Therefore, a truly independent test using local standard crosses emerges as a crucial probe in this field.

\subsection{Low-redshift profiles}
Polarized astrophysical sources offer a powerful independent test of the CMB hints of birefringence. Since photons from these sources are emitted after reionization, they probe only the birefringence accumulated in the late universe. Astrophysical sources with known redshifts enable tomographic measurements of the redshift dependence of the birefringence angle, offering a distinct advantage over CMB observations.

When the predominant fraction of the total rotation has already occurred before reionization, as in the ALP dark matter case, the residual rotation in the late universe is negligible. On the other hand, when the rotation predominantly occurs in the late universe, it is worth attempting an independent test using astrophysical standard crosses.

One of the simplest scenarios realizing late-time rotation is the case where the ALP plays the role of dark energy, known as quintessence~\cite{Fujita:2020ecn}. While the specific dynamics of the ALP field vary depending on the potential 
and parameter values, Ref.~\cite{Naokawa:2025shr} found that the redshift evolution of the birefringence angle exhibits a universal profile given by
\begin{equation}
    \beta(z) \equiv 1.77\beta_{\mathrm{CMB}}\int^z_0\frac{dz'}{(1+z')^4(1-\Omega_{\Lambda0})+(1+z')\Omega_{\Lambda0}}
    \,,
\end{equation}
where $\Omega_{\Lambda0}$ is the fractional energy density of dark energy. 
This universality arises from two approximations that are well justified when the ALP field acts as dark energy: (i) $\ddot{\phi}\ll 3H\dot{\phi}$ and (ii) $V_{,\phi}(\phi)\simeq \mathrm{const.}$, where the dot denotes the derivative with respect to time, $H$ is the Hubble expansion rate of the universe, $V_{,\phi}$ is the derivative of the ALP potential with respect to $\phi$.
The first condition ensures that the acceleration of the ALP field is sufficiently suppressed by the friction term, while the second ensures that the total field excursion is sufficiently small. Under these conditions, this profile accurately approximates the redshift evolution for potential-driven, slow-rolling quintessence, regardless of the specific form of the potential or the parameter values.

Since this profile is uniquely predicted, the only free parameter is 
$\beta_{\mathrm{CMB}}$. Furthermore, its distinctive curvature in 
redshift space enables a test that is robust against systematic offsets such as a global miscalibration angle. For these reasons, this dark energy profile is a natural first target for tomographic tests using local standard crosses. In the following sections, we perform a parameter search for $n$ and $\beta_{\mathrm{CMB}}$ based on the dark energy profile.

\section{Data}
The analysis presented in this paper is based on the standard crosses dataset published by BJB26. In their work, they combined data from the Cosmic Lens All-Sky Survey (CLASS)~\cite{Jackson:2007vm} and the Radio Fundamental Catalogue (RFC)~\cite{Petrov_2025} to construct the catalog. CLASS provides the polarization position angle ($\chi$) at 8.4~GHz (X-band), while the RFC provides the morphological position angle ($\psi$) across a wide range of frequencies, including the X, C, S, and U bands. We define $\theta = \chi - \psi-90~$deg from the catalog, where $\psi$ can be taken from several frequency bands. In this work, we consider two 
options: one uses the band-averaged $\psi$ over the four bands, 
$\theta_{\mathrm{avg}} = \chi - \psi_{\mathrm{avg}}-90~$deg, and the other uses the X-band 
data only, $\theta_{\mathrm{X}} = \chi - \psi_{\mathrm{X}}-90~$deg. Further details of the data are described in BJB26.

BJB26 found that the distribution of $\theta$ is well 
modeled as
\begin{equation}
    P(\theta) = (1-f)N(\theta; \mu,\sigma)+fU(\theta; -90^\circ,90^\circ),
\end{equation}
where $N(\theta;\mu,\sigma)$ is a Gaussian with mean $\mu$ and width $\sigma$, 
and $U(\theta;-90^\circ,90^\circ)$ is a uniform distribution. Allowing the 
parameters to depend on redshift, this generalizes to
\begin{equation}
    \label{26113002}
    P(\theta) = (1-f(z))N(\theta;\beta^{\rm th}(z),\sigma(z))+f(z)U(\theta;-90^\circ,90^\circ),
\end{equation}
where $\beta^{\mathrm{th}}(z)$ is the theoretical template of the 
profile to be tested, which in this paper is the dark energy profile.

Ref.~\cite{Namikawa:2026ext} analyzed the subset of the BJB26 sample with redshift information and performed the fitting described above in each redshift bin. They showed the results for the 6-bin and 12-bin cases and constrained large-angle models of cosmic birefringence originating in the early universe. In this work, we perform a tomographic test of cosmic birefringence originating in the late universe, following the methodology of Ref.~\cite{Namikawa:2026ext}.

\section{Constraints on cosmic birefringence}
\subsection{$n\neq0$ cases}
\label{26121301}
\begin{figure}[t]
\includegraphics[width=8.5cm,clip]{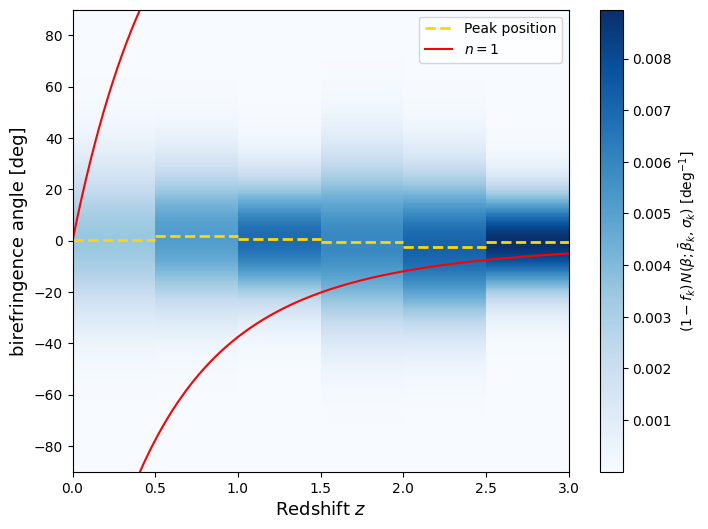}
\caption{An example view of the dark energy profile with $n\sim O(1)$ in the local universe and its rejection from BJB26 data. The red solid line is the dark energy profile with $n=1$. The blue color scale shows the sample distribution probability of the Gaussian component of standard crosses at each redshift bin with yellow dashed line showing the peak position. The parameters to draw it were taken from the binned histgram fitting in Ref.~\cite{Namikawa:2026ext}.}
\label{fig:n1_maki}
\end{figure}

\begin{figure}[t]
\includegraphics[width=8.5cm,clip]{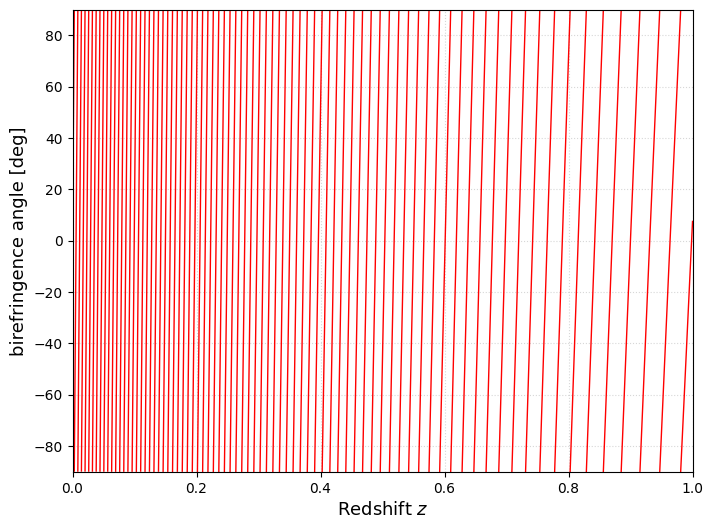}
\caption{
An example of a dark energy profile with large $n$ ($n=100$) exhibiting multiple sign flips in the late universe.
}
\label{fig:n100_maki}
\end{figure}

In this section, we constrain the large rotation angle cases with 
nonzero $n$. We begin with a qualitative discussion of their consistency with the data. When $|\beta_{\mathrm{CMB}}|$ is larger than $90^\circ$, the redshift profile $\beta(z)$ flips multiple times within $(-90^\circ, 90^\circ]$ at low redshift. Fig.~\ref{fig:n1_maki} shows the case $n=1$ as an example, and the number of flips increases with $n$, as shown in Fig.~\ref{fig:n100_maki}. The peak of the $\theta$ distribution of standard crosses should trace this redshift-dependent profile. However, the BJB26 data show that the peak remains at a nearly constant angle (around $0^\circ$) regardless of redshift \cite{Namikawa:2026ext}. Furthermore, the redshift-integrated histogram shows a clear peak around $0^\circ$, which is inconsistent with the expectation that large $\beta_{\mathrm{CMB}}$ would wash out the peak.

To quantitatively evaluate the discussion above, we perform a likelihood analysis over the range $|\beta_{\mathrm{CMB}}| \lesssim 10^3~\mathrm{deg}$, corresponding to $|n| \lesssim 5$. Following Ref.~\cite{Namikawa:2026ext}, the log-likelihood is defined as
\begin{equation}
    \label{26101701}
    \begin{aligned}
        \ln \mathcal{L} &= \sum_i\ln\left[(1-f(z_i))N(\beta_i:\beta^{th}(z_i),\sigma(z_i))\right.\\
        & \left.+f(z_i)U(\beta_i;-90^\circ,90^\circ)\right],
    \end{aligned}
\end{equation}
where $i$ labels each source in the sample, and the redshift information of individual sources enters via $\beta^{\mathrm{th}}(z_i)$. Since $\sigma(z_i)$ and $f(z_i)$ cannot be determined individually for each source, we bin the samples into $k~(1\sim N_\mathrm{bin})$ redshift bins and assume these parameters to be constant within each bin:
\begin{equation}
    \sigma(z_i) = \sigma_k ~~(z_k < z_i < z_{k+1})
    \,,
\end{equation}
\begin{equation}
    f(z_i) = f_k ~~(z_k < z_i < z_{k+1})
    \,. 
\end{equation}
The parameters to be fitted to the data are as follows:
\begin{equation}
    p = f_1,\cdots,~f_k,\sigma_1,\cdots,\sigma_k
    \,.
\end{equation}

\begin{figure}[h]
\includegraphics[width=8.5cm,clip]{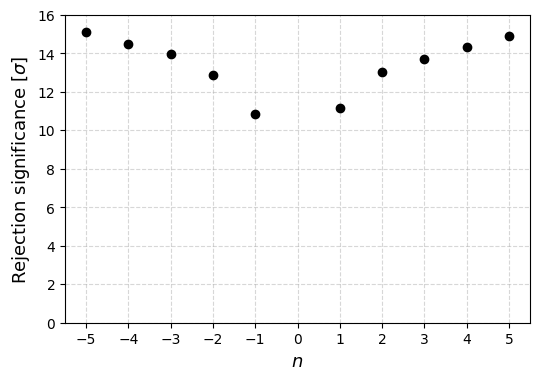}
\caption{The rejection significance of nonzero $n\sim O(1)$.}
\label{fig:significance_maki}
\end{figure}

In this work, we choose $N_\mathrm{bin}=6$. For each nonzero $n$, we searched for the best-fit $\beta_{\mathrm{CMB}}$ and performed a likelihood ratio test based on Wilks' theorem, with the following test statistic::
\begin{equation}
    \Delta\ln\mathcal{L}(n) = \max_{p}\ln\mathcal{L}(n=0,p) - \max_{\beta_{\mathrm{CMB}},~p}\ln\mathcal{L}(p)
\end{equation}
The results are shown in Fig.~\ref{fig:significance_maki} and demonstrate that all investigated nonzero $n$ cases are rejected at more than $10\sigma$, 
even when allowing $|\beta_{\mathrm{CMB}} - n\pi| \gg O(0.1)~\mathrm{deg}$.

Ref.~\cite{Naokawa:2024xhn} placed an upper limit of $|n| \lesssim 10^5$ from constraints on the coupling constant $g$ and $\phi(z_{\mathrm{CMB}})$. Ideally, one would explore all values of $n$ within this range using the same approach; however, this is not feasible in practice. As $n$ increases, the profile oscillates more and more rapidly at low redshift, as illustrated in Fig.~\ref{fig:n100_maki} for the case $n = 100$. This makes a reliable evaluation of the goodness of fit increasingly difficult, 
due to complications such as uncertainties in the redshift of each source.

However, such large $n$ cases are also not consistent with data.
These rapid oscillations would effectively randomize the observed 
polarization angles, washing out any peak in the $\theta$ histogram. 
The data, which show a clear peak, therefore appear inconsistent with large-$n$ cases. One might argue, however, that the observed peak is itself a reduced remnant of an intrinsically much sharper peak, partially washed out by the flipping profile.

To quantitatively assess this possibility, we performed the following simulation. We first prepared mock standard cross samples ($\chi - \psi$) with true parameters $f_{\mathrm{true}}$ and $\sigma_{\mathrm{true}}$, with a redshift distribution and sample size matched to those of BJB26. We then redistributed the polarization angles $\chi$ according to the dark energy profile with a given $n$, and fitted the resulting mock data to obtain the recovered $f$ and $\sigma$. This procedure was repeated over a grid of $(f_{\mathrm{true}}, \sigma_{\mathrm{true}})$ values to determine whether any combination can reproduce the observed $f$ and 
$\sigma$ reported by BJB26.

We performed this test for logarithmically spaced discrete values of $n$ 
up to $|n| \sim 10^5$ and find that for all tested nonzero $n$, the 
redistributed histogram becomes nearly uniform, regardless of the choice of $f_{\mathrm{true}}$ and $\sigma_{\mathrm{true}}$. To further quantify this, we generated a large number of mock datasets using the best-fit $f_{\mathrm{true}}$ and $\sigma_{\mathrm{true}}$, and applied a Kolmogorov--Smirnov test to assess the probability of reproducing the observed histogram. This analysis confirms that all tested nonzero $n$ cases are rejected with a rejection rate of unity.

This approach is somewhat less rigorous than the likelihood-based method presented earlier, as it neglects the redshift evolution of $f$ and $\sigma$. Nevertheless, given that large-$n$ profiles effectively randomize the polarization position angles, this simplification is well justified and the test remains a valid assessment. Summarizing the above, we conclude that dark energy profiles with nonzero $n$ are rejected with high statistical significance, and the only remaining case to be further investigated is $n = 0$.

\subsection{$n=0$ case}
\label{26113001}
To investigate the dark energy profile with $n = 0$, we evaluate the 
likelihood in Eq.~\eqref{26101701} with $\beta_{\mathrm{CMB}}$ included as an additional free parameter. The full parameter vector now consists of $2k+1$ free parameters:
\begin{equation}
    \theta_P = {\beta_{\mathrm{CMB}},~f_1,\cdots,~f_k,\sigma_1,\cdots,\sigma_k}
    \,. 
\end{equation}
We performed an MCMC analysis to explore the posterior distribution of these parameters for two datasets. The first uses only the X-band data, $\theta_{\mathrm{X}}$, and the second uses the 
band-averaged data $\theta_\mathrm{ave}$.

\begin{figure}[]
\includegraphics[width=8.5cm,clip]{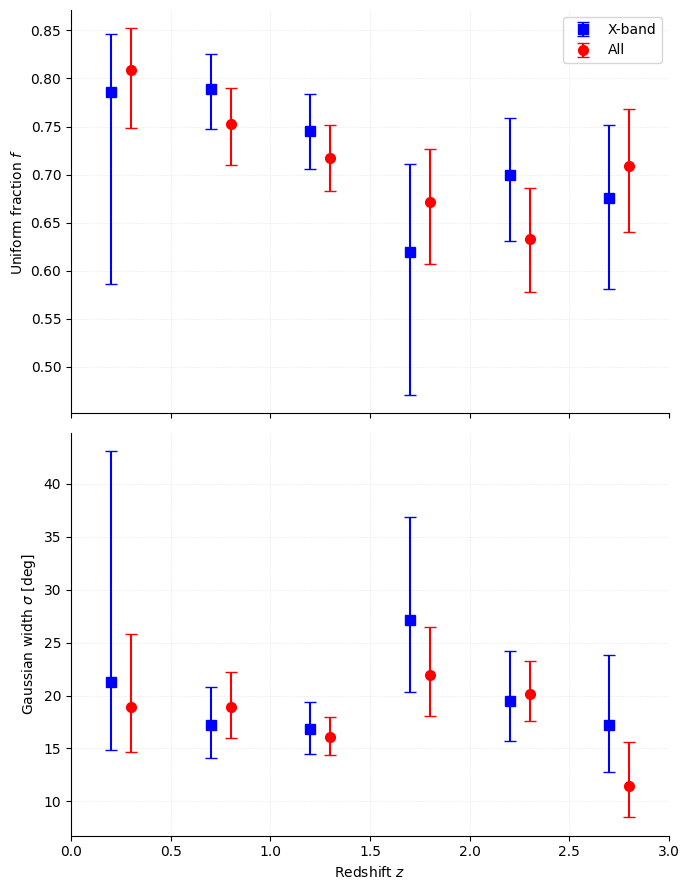}
\caption{The estimated values of $f(z_i)$ and $\sigma(z_i)$ in Eq.~(\ref{26113002}) for each redshift bin. The red circles and blue rectangles show the results from the band-averaged data (All) and the X-band data (X-band), respectively. To avoid overlap, the two data points at each redshift bin are slightly offset horizontally.}
\label{fig:params}
\end{figure}

\begin{figure*}[t]
\includegraphics[width=\textwidth,clip]{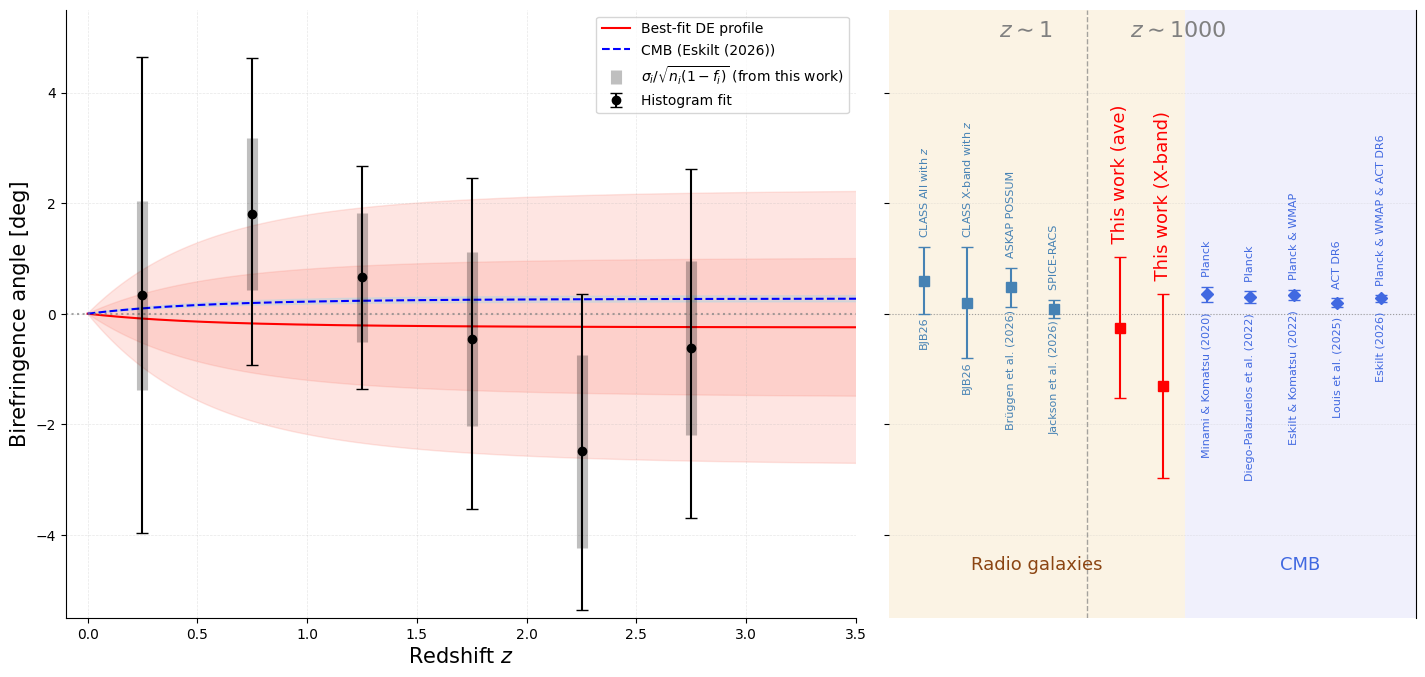}
\caption{Summary plot of the tomographic analysis of the BJB26 data for the $n = 0$ case and its comparison with previous results. In the left panel, we show the results of our tomographic analysis. The red solid 
line shows the dark energy profile estimated from the BJB26 
band-averaged data in Sec.~\ref{26113001}, with its $1\sigma$ and 
$2\sigma$ uncertainties (shaded regions). The overplotted red points 
with error bars show the estimated birefringence angle at each redshift 
bin. Since our analysis does not directly estimate $\beta(z_i)$ itself, 
we adopt the values obtained from a histogram fitting in each redshift 
bin, following Ref.~\cite{Namikawa:2026ext}. The shaded 
error bars show $\sigma/\sqrt{n_{\mathrm{sample}}(z_i)}$, where 
$\sigma$ is estimated in this work. The blue dashed line shows the dark 
energy profile assuming the current joint CMB constraint, with its 
$1\sigma$ uncertainty (shaded region). In the right panel, we plot 
representative previous measurements of the birefringence angle at 
$z \sim 1$ and $z \sim 10^3$ from radio galaxy standard crosses~\cite{Battye:2026apl, Bruggen:2026uiv, Jackson:2026evt} and CMB observations~\cite{Minami:2020odp, Diego-Palazuelos:2022dsq, Eskilt:2022wav, ACT:2025fju, Eskilt:2026imm}, respectively. The values of $\beta_{\mathrm{CMB}}$ 
estimated in this work are overplotted at $z \sim 10^3$.}
\label{fig:DEprofile}
\end{figure*}

We obtained $\beta_{\mathrm{CMB}}$ as the best-fit parameter of the MCMC as
\begin{equation}
    \beta_{\mathrm{CMB}} =-1.3\pm1.7~\mathrm{deg}~~~\mathrm{for}~~~\theta_\mathrm{X}
    \,, 
\end{equation}
\begin{equation}
    \beta_{\mathrm{CMB}} =-0.3\pm1.3~\mathrm{deg}~~~\mathrm{for}~~~\theta_\mathrm{ave}
    \,, 
\end{equation}
respectively.
The rest of the parameters regarding the histogram such as $\sigma_k,~f_k~(k=1-6)$ are summarized in Fig.~\ref{fig:params}. Fig.~\ref{fig:DEprofile} shows the dark energy profile with the estimated best-fit value of $\beta_{\mathrm{CMB}}$, along with its $1\sigma$ and $2\sigma$ confidence intervals.

The estimated $\beta_{\mathrm{CMB}}$ is consistent with zero, showing no evidence for a cosmic birefringence signal. Whereas, the value reported from CMB observations, $\beta_{\mathrm{CMB}} \sim 0.2-0.3~\mathrm{deg}$, remains within the $1\sigma$ interval. The result is also consistent with the global constraint from BJB26, $\beta \sim 0.6 \pm 0.6~\mathrm{deg}$, within the statistical uncertainties. However, despite sharing the same dataset, there is a non-negligible difference in the central values between our result and that of BJB26, with the sign also differing. This is likely due to the trend of negative mean values in the higher-redshift bins, as also visible in Fig.~\ref{fig:DEprofile}.

To check how the redshift dependence of $f(z)$ and $\sigma(z)$ is important, we also perform MCMC analysis using the same likelihood for $\theta_\mathrm{X}$ but with $N_{\mathrm{bin}} = 1$. We obtain
\begin{equation}
    \beta_{\mathrm{CMB}} = -0.4 \pm 1.6~\mathrm{deg}~~~\mathrm{for}~~~\theta_\mathrm{X}
    \,.
\end{equation}
Since the negative trend of $\theta$ at $z\gtrsim1.5$ still affects each sample, the best fit value is lower than $\beta_{\mathrm{CMB}} = 0.2 \pm 1.0~\mathrm{deg}$ obtained by BJB26 using the X-band subsample with redshift information.

\subsection{Frequency independence}
\label{26120401}
In this final section, we investigate constraints on the frequency 
dependence of cosmic birefringence. The most stringent current 
constraints are provided by Ref.~\cite{Eskilt:2022wav}. If the rotation occurs only in the early universe, the radio galaxy data offer no additional constraining power beyond those results. However, under the assumption that cosmic birefringence originates in the late universe, as discussed throughut this paper, the BJB26 dataset allows us to place significantly more stringent constraints, since the CLASS observations are at 8.4~GHz, which is approximately an order of magnitude lower in frequency than the lowest Planck band at 70~GHz.

Following Ref.~\cite{Eskilt:2022wav}, we model the frequency dependence of the birefringence angle as a power law,
\begin{equation}
    \beta_{\mathrm{model}}(\nu) = \beta_{0}\left(\frac{\nu}{\nu_0}\right)^d,
\end{equation}
where $\nu_0$ is a reference frequency, $d$ is the spectral index, and $\beta_0$ is the amplitude, which reduces to $\beta_{\mathrm{CMB}}$ when $d = 0$. The case $d = -2$ corresponds to Faraday rotation. Following Ref.~\cite{Eskilt:2022wav}, we set $\nu_0$ as 150 GHz.

Since the CMB measurements and the BJB26 radio galaxy measurements are independent, we estimate the free parameters $\beta_0$ and $d$ by 
maximizing the following combined likelihood, using the CMB result as a prior:
\begin{equation}
    \mathcal{L}_{\mathrm{RG\times CMB}} \;\propto\; 
    \mathcal{L}_{\rm RG}(\beta_0,d)\,\mathcal{L}_{\rm CMB}(\beta_0,d).
\end{equation}
Here $\mathcal{L}_{\rm RG}(\beta_0,d)$ is the likelihood for the BJB26 data point, defined as
\begin{equation}
    \ln\mathcal{L}_{\rm RG} = -\frac{1}{2}\left[
    \frac{\beta_{\rm RG} - \beta_0(8.4~\mathrm{GHz}/150~\mathrm{GHz})^d}{\sigma_{\rm RG}}
    \right]^2.
\end{equation}
$\mathcal{L}_{\rm CMB}(\beta_0,d)$ is the CMB prior. We construct the CMB prior by approximating the results of Ref.~\cite{Eskilt:2022wav} as a Gaussian distribution with no correlation between the parameters:
\begin{equation}
    \ln\mathcal{L}_{\mathrm{CMB}}(\beta_0,d) = -\frac{1}{2}\left[
    \frac{(\beta_0-\beta_{0,\mathrm{CMB}})^2}{\sigma_{\beta_0}^2} 
    + \frac{(d-d_{\mathrm{CMB}})^2}{\sigma_d^2} \right].
\end{equation}
We adopt $\beta_{0,\mathrm{CMB}} = 0.33$, $\sigma_{\beta_0} = 0.12$, 
and $d_{\mathrm{CMB}} = -0.37$ from Ref.~\cite{Eskilt:2022wav}, with 
an asymmetric uncertainty on $d$: $\sigma_d = 0.49$ for 
$d \geq d_{\mathrm{CMB}}$ and $\sigma_d = 0.64$ for 
$d < d_{\mathrm{CMB}}$.

\begin{figure}[t]
\includegraphics[width=8.5cm,clip]{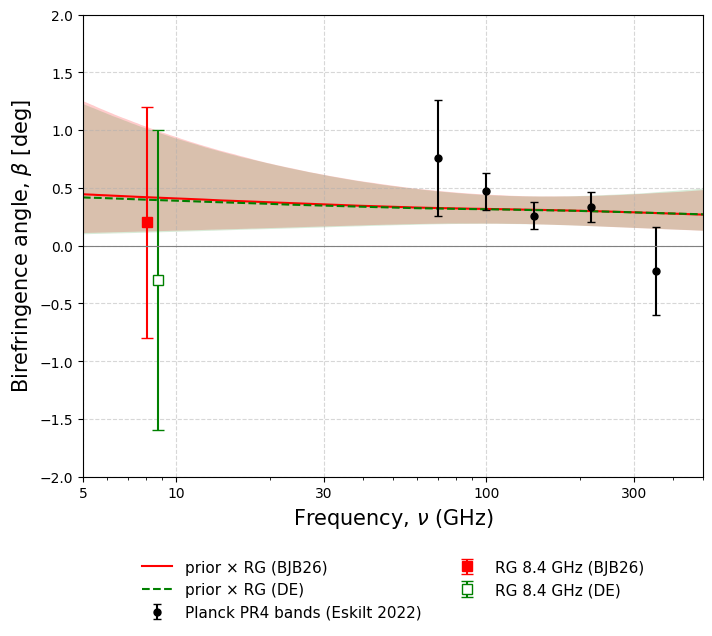}
\caption{Joint constraints on the frequency dependence of the measured birefringence angle from radio galaxies and the CMB. We show the posterior distribution from the MCMC analysis in Sec.~\ref{26120401}, with each data point overplotted.}
\label{fig:freq}
\end{figure}

We perform an MCMC analysis to estimate the best-fit parameters 
$\beta_0$ and $d$. For the BJB26 data point at 
$8.4~\mathrm{GHz}$, we consider two cases: $\beta_{\mathrm{RG}} = 0.2 \pm 1.0~
\mathrm{deg}$ from the original BJB26 estimate based on the overall 
histogram, and $\beta_{\mathrm{RG}} = -0.3 \pm 1.3~\mathrm{deg}$ 
estimated in this work, assuming the dark energy profile. The resulting constraints are shown in Fig.~\ref{fig:freq}.

The estimated parameters are 
\begin{equation}
    \beta_0 = 0.31\pm0.12~\mathrm{deg},~~ d=-0.12^{+0.39}_{-0.32}, 
\end{equation}
\begin{equation}
    \beta_0 = 0.31\pm0.12~\mathrm{deg},~~ d=-0.11^{+0.39}_{-0.33}, 
\end{equation}
for the two cases, respectively. The addition of the BJB26 data point at 
$8.4~\mathrm{GHz}$, which extends the frequency coverage to well below that of the CMB observations, significantly improves the constraints on the spectral index. As a result, $d=-2$ (Faraday rotation) as the origin of the reported birefringence signal is excluded at more than $5\sigma$ in both cases.

In this study, we tested cosmic birefringence at low redshift and 
established a methodology for such tests. We focused in particular on the universal redshift profile for dark-energy-driven cosmic 
birefringence proposed in Ref.~\cite{Naokawa:2025shr}, which we argue should be the primary target for observational tests. This is because the profile is model-independent for cosmic birefringence induced by potential-driven, slow-rolling quintessence --- the simplest extension of the standard model that can explain the CMB signal via late-universe rotation. Furthermore, the sensitivity of the current standard cross dataset is not sufficient to discriminate between different profile shapes beyond this leading-order template.

We first investigated the dark energy profile with the $n\pi$ phase 
ambiguity. We found that all nonzero $n$ cases are inconsistent with 
the BJB26 standard cross dataset, and are thus rejected. Although we 
tested only the dark energy profile, it is reasonable to conclude from the same argument presented in Sec.~\ref{26121301} that any late-universe scenario involving a large rotation angle is similarly ruled out. Therefore, the remaining target for future investigation is the $n = 0$ case, corresponding to a total rotation of $O(0.1)~\mathrm{deg}$. The obtained constraints for the $n=0$ case in this work are consistent with zero, while also including the value reported from CMB observations within the $1\sigma$ interval.

Although the current standard cross dataset does not yet have sufficient sensitivity to test this scenario conclusively, we have established the basic methodology and performed the first dedicated tomographic analysis of the dark energy profile including the redshift information of each sample. This method allows us, for the first time, to rigorously compare the birefringence angle measured at $z \sim 1$ with that measured from the CMB, by extrapolating the former to $z \sim 10^3$. Exploiting this, we also placed the most stringent constraints to date on the frequency dependence of the birefringence angle in the late-universe scenario, strongly supporting the absence of any frequency dependence.

Another important point of testing dark energy profile is its uniquely predicted redshift profile. The unique curvature of the profile at $z\simeq1$ makes it possible to detach the signal $\beta(z)$ of cosmic birefringence with a systematic offset such as a miscalibration $\alpha$. Although the current dataset will not yet have the sensitivity to 
distinguish profile shapes, testing the curvature of the dark energy 
profile using samples at $z \lesssim 1$ will be crucial for ultimately 
confirming the signal, while samples at $z \gtrsim 1$, where the 
profile amplitude is larger, will contribute to improving the overall 
statistical precision.

In this study, we used about 3,000 samples with redshft information out of about 7,000 samples from BJB26. Since the precision of standard cross is roughly proportional to $\sigma/\sqrt{n_{\mathrm{sample}}}$, we need $O(10^2)$ times larger samples, corresponding to $O(10^5)$ samples to reach $O(0.1)~$deg precision. This is roughly consistent with the estimation by Ref.~\cite{Naokawa:2025shr}. The latest works aimed at increasing the sample size using SPICE-RACS~\cite{Jackson:2026evt} 
and POSSUM~\cite{Bruggen:2026uiv} are encouraging steps toward this goal.

As a future prospect, POSSUM is the most promising survey for approaching the required sample size. POSSUM is expected to deliver approximately 800,000 high-quality polarized sources by the end of the 2020s~\cite{Vanderwoude_2024}. With careful source selection, there is a realistic prospect of detecting or ruling out the dark energy profile. In the 2030s, the SKA rotation measure grid survey~\cite{OSullivan:2026auw, heald2020magnetismsciencesquarekilometre} will further improve the quality of the standard cross dataset and enable a more definitive test of this signal. With a sufficiently large sample, one could even distinguish between different quintessence models~\cite{Kamada:2026vbw, Minotti:2026bkc, Minotti:2026ivu}.

While ASKAP and SKA will substantially increase the sample size of standard crosses, observations at different frequencies and spatial scales, as demonstrated by BJB26, will remain important. In addition, high-angular-resolution targeted observations with ~\cite{Wootten_2009} or the ngVLA~\cite{Wilner:2024bbb} will play a crucial role in elucidating the physical mechanism underlying standard crosses and in identifying new classes of standard cross sources. Redshift follow-up of the samples is also essential for tomographic tests; in particular, spectroscopic observations with 
facilities such as Subaru~\cite{PFSTeam:2012fqu}, DESI~\cite{DESI2018}, and Euclid~\cite{Euclid} will contribute 
significantly. Thus, tomographic tests with standard crosses will open a new frontier in observational cosmology through multiwavelength astronomy.

\begin{acknowledgments}
We thank R. Battye, N. Jackson, and I. Brown for sharing their dataset from BJB26 and for many fruitful discussions. In this work, we used large language models (LLMs), including ChatGPT and Claude, for 
assistance with coding and manuscript preparation. F.N. acknowledges the Forefront Physics and Mathematics Program to Drive Transformation (FoPM), a World-leading Innovative Graduate Study (WINGS) Program, the University of Tokyo. F.N. also thanks the finacial support from JSPS KAKENHI Grant Numbers 24KJ0668, 20H05850, 23K20035, The ANRI Fellowship, and PID2023-146372OB-I00, funded by MICIU/AEI/10.13039/501100011033 and by ERDF, EU. TN acknowledges support from JSPS KAKENHI Grants No. JP25K00996, and No. JP26H00405, and from JST EXPERT-J, Japan Grant No. JPMJEX2508. The Kavli IPMU is supported by World Premier International Research Center Initiative (WPI Initiative), MEXT, Japan. 

\end{acknowledgments}

\bibliographystyle{mybst}
\bibliography{cite}

\end{document}